\documentclass[a4paper,11pt,table]{article}
\usepackage{amssymb,amsmath,latexsym,color,amsthm,authblk,mathpazo,palatino,bbding,setspace,datetime,breakcites,hyphenat,microtype,diagbox,tikz,xcolor,tkz-graph,subcaption,graphicx,titlesec, geometry}
\newtheorem*{theorem*}{Theorem}
\usepackage[round,authoryear]{natbib}
\usepackage{hyperref,theoremref}
\usepackage[titletoc,title]{appendix}
\usepackage{mathtools}
\usepackage{bm}
\usepackage{esvect}
\usepackage{bm}
\usepackage{esvect}
\usepackage{comment}
\usepackage[shortlabels]{enumitem}
\usepackage{float}
\usepackage{amssymb}
\restylefloat{table}

\definecolor{armygreen}{rgb}{0.29, .8, 0.13}
\definecolor{auburn}{rgb}{0.43,0.21, 0.1}
\definecolor{burgundy}{rgb}{0.5,0.0, 0.13}
\definecolor{medium red}{rgb}{.490,.298,.337}
\definecolor{dark red}{rgb}{.235,.141,.161}

\hypersetup{
	colorlinks = true,
	linkcolor = {blue},
	citecolor = {blue},
    urlcolor = {black},
	linkbordercolor = {white},
}

\let\OLDthebibliography\thebibliography
\renewcommand\thebibliography[1]{
	\OLDthebibliography{#1}
	\setlength{\parskip}{0pt}
	\setlength{\itemsep}{0pt plus 0.1ex}
}

\DeclareFontFamily{U}{mathx}{\hyphenchar\font45}
\DeclareFontShape{U}{mathx}{m}{n}{<-> mathx10}{}
\DeclareSymbolFont{mathx}{U}{mathx}{m}{n}
\DeclareMathAccent{\widebar}{0}{mathx}{"73}

\titleformat{\section}[block]{\normalfont\bfseries\scshape\Large\filcenter}{\thesection .}{1em}{}
\titleformat{\subsection}{\normalfont\scshape\large}{\thesubsection}{1em}{}
\titleformat{\subsubsection}{\normalfont\scshape\large}{\thesubsubsection}{1em}{}

\newtheorem{theorem}{Theorem}
\newtheorem{proposition}{Proposition}
\newtheorem{claim}{Claim}
\newtheorem{lemma}{Lemma}
\newtheorem{corollary}{Corollary}

\theoremstyle{definition}
\newtheorem{definition}{Definition}

\theoremstyle{remark}
\newtheorem{remark}{\textbf{\textsc{Remark}}}

\newdateformat{monthyeardate}{\monthname[\THEMONTH], \THEYEAR}

\usepackage{fancyhdr}
\title{\textsc{Aggregation of Sequentially Rationalizable Choice}}
\author[1]{Daivik Dev\footnote{Contact: \href{mailto: daivikdev44@gmail.com}{daivikdev44@gmail.com}}}
\author[2]{Soumyarup Sadhukhan\footnote{Contact: \href{mailto: soumyarup.sadhukhan@gmail.com}{soumyarup.sadhukhan@gmail.com}}}

\affil[1]{\small Indian Statistical Institute Kolkata}
\affil[2]{\small Indian Institute of Technology Kanpur}
\date{}

\begin{document}
\maketitle
	\begin{abstract}	
    \begin{spacing}{1.2}
        \noindent  
	We study the aggregation of sequentially rationalizable choice functions and correspondences, where choices are obtained through the successive application of two rationales rather than a single preference relation. We consider two notions of independence: independence across menus and monotone independence. For single-valued choices, we show that every aggregator on the domain of rational shortlist methods satisfying independence across menus and unanimity is dictatorial. For choice correspondences, we establish a more general impossibility result: on any domain containing all rational choice functions and satisfying expansion (\(\gamma\)) and WWARP, every aggregator satisfying monotone independence and unanimity is dictatorial. As a consequence, dictatorship also prevails on the domain of two-stage sequentially rationalizable choice correspondences. Our results show that relaxing the classical rationality assumption to accommodate sequential decision-making does not overcome the restrictive implications of Arrovian independence conditions. 
    \end{spacing}
		
		\end{abstract}

\vspace{4mm}
		

\section{Introduction}
Arrow's impossibility theorem \citep{arrow1951social} is one of the foundational results in social choice theory. It establishes that, in the presence of at least three alternatives, every social welfare function defined on the unrestricted domain of individual preference orderings and satisfying weak Pareto and independence of irrelevant alternatives is dictatorial. The theorem highlights a fundamental conflict between the rationality of collective preferences and certain seemingly reasonable requirements on the aggregation procedure. In Arrow's own words, the impossibility theorem reflects a ``height of bad luck" \citep{arrow1952rationality}.

One direction in which the literature has sought to overcome Arrow's impossibility is by relaxing the rationality requirements imposed on individual and collective preferences. For example, replacing transitivity of collective preferences by quasi-transitivity permits certain non-dictatorial, albeit oligarchic, aggregation procedures \citep{sen1969quasitransitivity,gibbard2014social,mascolell1972general}. In this paper, we pursue a different approach to relaxing rationality. Rather than weakening the properties of a single preference relation, we consider choices that arise from the successive application of multiple rationales, focusing specifically on the case of two rationales.

An alternative approach to studying collective decision-making is to aggregate individual choice functions directly, rather than their underlying preference orderings. In this framework, rationality requirements can be expressed through axioms of internal consistency of choice, such as the expansion property and the Weak Axiom of Revealed Preference. Classical results establish the relationship between such consistency properties and rationalizability by a preference relation \citep{arrow1959rational,sen1971choice,sen1993internal}. The choice-theoretic framework, however, also allows us to investigate aggregation on domains of choice functions that need not admit such a rationalization.

In this paper, we focus on the class of choice functions and correspondences that are \textit{sequentially rationalizable} by two rationales. Formally introduced by \citet{manzini2007sequentially}, a two-stage sequentially rationalizable choice function, also known as a \textit{Rational Shortlist Method} (RSM), models a decision-maker who employs a two-stage procedure to choose from a given menu. In the first stage, inferior alternatives are eliminated using an asymmetric binary relation, say \(P_1\). In the second stage, a unique alternative is selected from the remaining alternatives using a second asymmetric binary relation \(P_2\). The two rationales are applied in this fixed sequence, independently of the menu, and the ordered pair \((P_1,P_2)\) is said to sequentially rationalize the choice function. A natural extension of this procedure to choice correspondences allows multiple alternatives to be selected at the second stage.

A simple behavioural motivation for considering RSMs is that a decision-maker may find it easier to identify alternatives that should be eliminated than to determine which alternative is ultimately the most desirable. From a mathematical perspective, an important feature distinguishing RSMs from rational choice functions is that they admit cyclic binary choices. For instance, a decision-maker may choose \(x\) over \(y\), \(y\) over \(z\), and \(z\) over \(x\), and yet her choice function may be sequentially rationalizable by two rationales. As we shall see, the availability of such cyclic choices plays a crucial role in our impossibility result for choice functions.

The main result of \citet{manzini2007sequentially} characterizes RSMs through two axioms of internal consistency of choice: Expansion and the Weak Weak Axiom of Revealed Preference (WWARP). Expansion requires that if an alternative is chosen from each of two menus, it must also be chosen from their union. WWARP requires that if \(x\) is chosen from both the binary menu \(\{x,y\}\) and a larger menu \(T\), then \(y\) cannot be chosen from any intermediate menu containing both \(x\) and \(y\). The formal definitions of these properties are presented in Section 2. Although this characterization does not extend to arbitrary choice correspondences, \citet{garciaSanz2015sequential} establish an analogous characterization for choice correspondences satisfying an additional consistency property called Choosing Without Dominated Elements (CWDE).

The relevance of RSMs to collective decision-making can be illustrated in the context of voting. Consider a voter in a multiparty electoral system. Rather than evaluating all political parties using a single preference ordering, the voter may first eliminate certain parties on the basis of ideological considerations, previous political exposure, or personal convictions. The remaining parties may then be evaluated according to their policies, candidates, or past performance. Such a decision-making procedure can naturally be modelled using two successive rationales. If voters follow different two-stage procedures, a natural question is whether their individual choices can be aggregated into a collective choice that is itself sequentially rationalizable, while respecting certain reasonable requirements on the aggregation procedure.

A central issue in addressing this question is how to formulate an appropriate notion of independence in the choice-theoretic framework. In the classical framework of preference aggregation, Arrow's Independence of Irrelevant Alternatives (IIA) can be expressed as a notion of  \textit{binary independence}, requiring that the collective preference between two alternatives depend solely on the individual preferences between those two alternatives. When aggregating choice functions or correspondences directly, different notions of independence can be formulated. In this paper, we consider two such notions: \textit{Independence Across Menus} (IAM) \citep{kretz2026arrovian} and \textit{Monotone Independence} (MI) \citep{nehring2002strategy,nehring-puppe-2010}. IAM requires that the collective choice from a given menu depend solely on the individual choices from that menu, independently of their choices from all other menus. MI, on the other hand, in addition to IAM, requires a form of monotonicity in collective choice with respect to the supporting coalition of an alternative in a menu. More precisely, if the supporting coalition of an alternative in a menu weakly expands (including the case where it remains unchanged), the alternative must remain collectively chosen if it was chosen before. Alongside these independence requirements, we impose the principle of unanimity, which requires that whenever all individuals have the same choice function (or correspondence), the collective choice function (or correspondence) coincides with it. This serves as a natural, albeit weaker, counterpart to Arrow's weak Pareto principle in our choice-theoretic framework.

Although the domain of sequentially rationalizable choice functions appears promising from the perspective of relaxing classical rationality, our first result establishes that every choice function aggregator defined on the domain of RSMs satisfying unanimity and independence across menus is dictatorial. We then turn to the aggregation of choice correspondences. Under the stronger requirement of monotone independence, we establish a more general impossibility result: on any domain of choice correspondences that contains all rational choice functions and whose elements satisfy expansion and WWARP, every aggregator satisfying unanimity and monotone independence is dictatorial. As a consequence, we establish dictatorship on the entire domain of two-stage sequentially rationalizable choice correspondences, without imposing the additional restriction of CWDE. Whether independence across menus, together with unanimity, is also sufficient to establish dictatorship on this domain remains an open question.

Interestingly, although expansion plays a central role in both impossibility results, the two proofs exploit the richness of the respective domains in different ways. In the choice-function setting, the availability of cyclic binary choices plays a crucial role in establishing dictatorship under independence across menus. In the correspondence setting, the stronger requirement of monotone independence allows us to establish dictatorship using only rational choice functions to construct the individual choice profiles, together with expansion and WWARP of the collective choice correspondence. Our results thus add to the instances of Arrow's ``height of bad luck", showing that even when classical rationality is relaxed to accommodate two-stage decision-making, the restrictive implications of Arrovian aggregation principles persist.

\subsection*{Related Literature}

The study of collective decision-making through the direct aggregation of individual choice functions dates back to the work of \citet{aizerman1986voting}, who developed a framework based on voting operators. \citet{aleskerov1993functional} extended this framework to non-monotonic voting operators and studied their properties under different normative and rationality requirements. Impossibility results in the choice correspondence aggregation framework have also been studied by \citet{stefanescu1997impossibility}. In the context of non-rational choice, \citet{shelah2005arrow} investigates the extent to which Arrow-type impossibility results extend to symmetric domains of choice functions defined on binary menus. For further work on the aggregation of choice functions on non-rational domains, see \citet{roy2025aggregation}.

A related strand of literature studies Arrovian impossibility through the more general framework of judgment aggregation. Following the seminal contribution of \citet{list2002aggregating}, the literature has explored the implications of different formulations of independence and collective rationality \citep[see, for example,][]{pauly2006logical}. Of particular relevance to our work is the abstract Arrovian aggregation framework developed by \citet{nehring2002strategy,nehring-puppe-2010}, which provides a general methodology for identifying domains on which non-dictatorial aggregation is impossible. Our formulation of monotone independence is closely related to this framework, although we establish our results through direct arguments.

Our work is most closely related to \citet{kretz2026arrovian}, who investigate how the possibility of Arrovian aggregation depends on the internal consistency properties of choice correspondences. Under monotone independence and unanimity, they obtain several possibility and impossibility results, highlighting the central role of expansion in establishing dictatorship. They also introduce independence across menus as a weaker notion of independence in their concluding discussion. Our results contribute to both aspects of their analysis. We discuss the mathematical connections between their results and ours in Section \ref{sec_5_1}.

More recently, \citet{katz2020limits} study the aggregation of single-valued choice functions satisfying WWARP. Under a weaker notion of independence that allows collective choices from a menu to depend on individual choices from its submenus, they establish the existence of non-dictatorial delegation rules that preserve WWARP. Another work \citet{sandroni2021comment} establish a more general possibility result under a similar notion of independence for domains containing all almost rational choice functions. These are choice functions whose violations of WARP are confined to comparisons involving the universal menu as the larger menu (we discuss these in detail in Section \ref{sec_5_2}). \citet*{borah2023arrowian} also employ rational shortlist methods in an Arrovian framework. Their approach, however, differs from ours in that individual choices are endogenously determined, with the collective preference ordering serving as the second rationale for individuals. They investigate the existence of an equilibrium in which individual and collective choices are mutually consistent.

\subsection*{Organization of the Paper}
The rest of the paper is organized as follows. Section \ref{sec_2} introduces the model, basic definitions, and relevant results concerning sequentially rationalizable choice. Section \ref{sec_3} presents our impossibility result for choice functions, while Section \ref{sec_4} investigates the aggregation of choice correspondences and establishes a more general impossibility result. Section \ref{sec_5} discusses the connections between our results and those of \citet{kretz2026arrovian} and \citet{katz2020limits}. Finally, Section \ref{sec_6} concludes with a discussion of our findings and directions for future research.

\section{Preliminaries}\label{sec_2}
Let $A$ be a set of $m \geq 3$ alternatives and $\mathcal{A}$ be the collection of all menus (subsets) of $A$ not containing $\emptyset$, i.e., $\mathcal{A}=2^A\setminus \{\emptyset\}$. The set of all menus of $A$ with cardinality $k$, $1 \leq k \leq m$, is denoted by $\mathcal{A}_k$. A preference on $A$ is a linear order (complete, transitive, and anti-symmetric binary relation) on $A$. A \textit{choice function} $C$ is a mapping $C:\mathcal{A} \to A$ such that $C(T)\in T$ for all $T \in \mathcal{A}$. Let $\mathcal{C}(\mathcal{A})$ be the set of all choice functions on $\mathcal{A}$.

Let $N=\{1,\ldots,n\}$ be a finite set of $n \geq 2$ agents. An element $\boldsymbol{C_N}$ in $\mathcal{C}^n$ is called a \textit{choice function profile}.\footnote{We denote by $\mathcal{C}^n$ the n-fold product of  $\mathcal{C}$, that is, the set $(\mathcal{C})^n$.} A subset $ \emptyset \neq \mathcal{D}$ of $\mathcal{C}$ is called a \textit{domain} (of admissible choice functions). 

A \textit{choice function aggregator} on $\mathcal{D}^n$ is a mapping $f: \mathcal{D}^n \to \mathcal{D}$. For ease of presentation, we use the notation $f_T(\boldsymbol{C_N})$ to denote $f(\boldsymbol{C_N})(T)$. In other words, for a profile $\boldsymbol{C_N}$, we denote the choice made by $f(\boldsymbol{C_N})$ from menu $T$ by $f_T(\boldsymbol{C_N})$.

In line with Arrow's formulation, we would surely want our aggregator to satisfy some desirable properties. To begin with, we define unanimity of a choice aggregator, which simply says that if everybody has the same choice function as input, the aggregator must select that as the output. 

\begin{definition}\label{def_2}
	A choice aggregator $f:\mathcal{D}^n(\mathcal{A}) \to \mathcal{D}(\mathcal{A})$ satisfies \textit{Unanimity} if, for all profiles $\boldsymbol{C_N}$ with $C_1=\cdots=C_n=C$,
	$$f(\boldsymbol{C_N})=C.$$
\end{definition}

\begin{definition}
	A choice aggregator $f:\mathcal{D}^n(\mathcal{A}) \to \mathcal{D}(\mathcal{A})$ satisfies \textit{Independence across Menus} (IAM) if, for all profiles $\boldsymbol{C_N}$, $\boldsymbol{C_N'}$, and menus $T \in \mathcal{A}$,
	$$[C_i(T)=C_i'(T) \mbox{ for all } i=1,\ldots,n]\Rightarrow [f_T(\boldsymbol{C_N})=f_T(\boldsymbol{C_N'})].$$
\end{definition}

\begin{definition}
	A choice aggregator $f:\mathcal{D}^n(\mathcal{A}) \to \mathcal{D}(\mathcal{A})$ is \textit{dictatorial} if there exists an agent $i \in N$ such that for all profiles $\boldsymbol{C_N}$ and all menus $T \in \mathcal{A}$,  
	$$f_T(\boldsymbol{C_N})=C_i(T).$$
\end{definition}

We now formally define the special class of choice functions that is called Rational Shortlist Method (RSM) and more generally, Sequentially Rationalizable Choice functions, as introduced in \cite{manzini2007sequentially}. For an asymmetric binary relation $P$ on $A$ and a nonempty menu $T\subseteq A$, let \[ \max_P(T)=\{x\in T:\nexists y\in T \text{ such that } yPx\}. \]

\begin{definition}
A choice function \(C\) is an RSM, or a two-stage sequentially rationalizable choice function, if there exists an ordered pair \((P_1,P_2)\) of two asymmetric binary relations on \(A\) such that, for every \(T\in\mathcal{A}\),
\[
\{C(T)\}=\max_{P_2}\big(\max_{P_1}(T)\big).
\]
\end{definition}
Note that $C(T)$ is an alternative, whereas $\max_P(\cdot)$ is set-valued, which explains the use of the singleton $\{C(T)\}$ in the definition. The two rationales are thus required to be jointly decisive, in the sense that their successive application yields a unique alternative from every nonempty menu.

We can similarly define a k-sequentially rationalizable choice function by considering rationales $(R_1, R_2,\ldots, R_k)$. Let $\mathcal{S}(\mathcal{A})$ denote the set of all RSMs on $\mathcal{A}$ and again, we simply write it as $\mathcal{S}$ when $\mathcal{A} = 2^A \setminus \{\emptyset\}$. Furthermore, consider the following two properties of choice functions:
\begin{definition}
A choice function $C$ satisfies the \textit{expansion property} ($\gamma$) if, for all $S,T\in\mathcal A$, \[ C(S)=C(T)=x \quad\Longrightarrow\quad C(S\cup T)=x. \]
\end{definition}
Repeated applications of expansion ensure that if an alternative is chosen from each of a finite collection of menus, then it is also chosen from their union.

\begin{definition}
    A choice function $C$ satisfies the \textit{Weak Weak Axiom of Revealed Preference (WWARP)} if for all $S, T \in \mathcal{A}$ and all distinct $x,y\in A$ with $\{x,y\} \subseteq S \subseteq T$, $$[x = C(\{x,y\}) = C(T)] \implies [C(S) \ne y].$$ 
\end{definition}

\begin{remark}
     WWARP states that if an individual chooses Biryani over Noodles in a pairwise comparison and in a larger menu with some other items, then the individual will not choose Noodles in any other menu containing Biryani and items from that larger menu. The property has been named Weak WARP as it is a weakening of the Weak Axiom of Revealed Preference (WARP) as introduced in \cite{samuelson1938note}, which states that if Biryani is chosen on a menu that contains Noodles, then on any menu containing both Biryani and Noodles, the individual will not choose Noodles. 
\end{remark}
The main result of \cite{manzini2007sequentially} characterizes 2-sequentially rationalizable choice functions by the above two properties. Formally, they prove the following result.

\begin{theorem*}\label{mm_main}
A choice function $C: \mathcal{A} \to A$ is an RSM if and only if it satisfies expansion ($\gamma$) and WWARP. 
\end{theorem*}

\section{Result on choice functions}\label{sec_3}
We begin by introducing some notation. Let $h:\mathcal S^n\to\mathcal S$ be a choice aggregator satisfying IAM. For every profile $\boldsymbol C_N\in\mathcal S^n$ and every menu $T\in\mathcal A$, the aggregate choice $h_T(\boldsymbol C_N)$ depends only on the tuple $(C_1(T),\ldots,C_n(T))$. Accordingly, we write
\[
h_T(C_1(T),\ldots,C_n(T))
\]
to denote the aggregate choice from $T$ at any profile with the corresponding individual choices from $T$. If $h$ additionally satisfies unanimity, then
\[
h_T(x,\ldots,x)=x
\]
for every $T\in\mathcal A$ and every $x\in T$. We refer to this property as menu-wise unanimity.

We next present our main result in this section which shows that on the domain of RSMs, every aggregator satisfying unanimity and IAM must be dictatorial.

\begin{theorem}\label{thm_1}
Let $n\geq 2$ and let
$f:\mathcal{S}^n\to\mathcal{S}$
be a choice aggregator satisfying IAM and unanimity. Then there exists an agent $i\in N$ such that, for every menu $T\in\mathcal{A}$ and every profile $\boldsymbol{C_N}\in\mathcal{S}^n$,
\[
f_T(\boldsymbol{C_N})=C_i(T).
\]
\end{theorem}

\begin{proof}  We prove the theorem by induction on the number of agents. We first establish a useful preliminary observation and then consider the case of two agents, which forms the base case of our induction argument.
 
\begin{lemma}\label{lem_3}
Let $f:\mathcal S^n\to\mathcal S$ be a choice aggregator satisfying IAM. If there exists an agent $i\in N$ who dictates  $f$ on every binary menu, then $i$ is a dictator for $f$.
\end{lemma}

\begin{proof}
Fix an arbitrary menu $T\in\mathcal A$ with $|T|\geq 3$ and an arbitrary profile $\boldsymbol C_N\in\mathcal S^n$. Let $x_j=C_j(T)$ for every $j\in N$. For each $j\in N$, consider a rational choice function $\widehat C_j$ induced by a linear order that ranks $x_j$ above every other alternative in $T$. Thus, $\widehat C_j(T)=x_j=C_j(T)$ for every $j\in N$. Moreover, as $\widehat C_i$ is rational, for every $z\in T\setminus\{x_i\}$, $ \widehat C_i(\{x_i,z\})=x_i$. Since every rational choice function is an RSM, $\widehat{\boldsymbol C}_N\in\mathcal S^n$. Now, as agent $i$ dictates $f$ on every binary menu, we have
\[
f_{\{x_i,z\}}(\widehat{\boldsymbol C}_N)
=\widehat C_i(\{x_i,z\})=x_i
\qquad\forall z\in T\setminus\{x_i\}.
\]
Since the aggregate choice function $f(\widehat{\boldsymbol C}_N)$ satisfies the expansion property $(\gamma)$, applying it repeatedly, we obtain $ f_T(\widehat{\boldsymbol C}_N)=x_i$. Finally, by IAM,
\[
f_T(\boldsymbol C_N)
=f_T(\widehat{\boldsymbol C}_N)
=x_i=C_i(T).
\]
Since the conclusion holds by assumption for binary menus and trivially for singleton menus, the proof is complete.
\end{proof}

Our next proposition shows that for two agents, every choice aggregator satisfying IAM and unanimity is dictatorial.

\begin{proposition}\label{prop_1}
Let $n=2$ and $f:\mathcal{S}^2\to\mathcal{S}$ be a choice function aggregator satisfying IAM and unanimity. Then there exists an agent $i\in \{1,2\}$ such that, for every menu $T\in \mathcal{A}$ and every profile $(C_1,C_2)\in\mathcal{S}^2$,
\[
f_T(C_1,C_2)=C_i(T).
\]
\end{proposition}
\begin{proof} Let
$f:\mathcal{S}^2\to\mathcal{S}$ be a choice aggregator satisfying IAM and unanimity. In view of Lemma \ref{lem_3}, we need to show that $f$ is dictatorial over the binary menus; that is, there exists an agent $i\in \{1,2\}$ such that, for every binary menu $B\in \mathcal{A}$ and every profile $(C_1,C_2)\in\mathcal{S}^2$,
\[
    f_B(C_1,C_2)=C_i(B).
\]
We begin with a lemma that will be used repeatedly throughout the proof.

\begin{lemma}\label{lem_1}
Let $x,y,z\in A$ be distinct. For every $w\in\{x,y,z\}$, there exists an RSM $C$ such that
\[
C(\{x,y\})=x,\qquad
C(\{y,z\})=y,\qquad
C(\{x,z\})=z \qquad and \qquad
C(\{x,y,z\})=w.
\]
\end{lemma}

\begin{proof}
We prove the result for $w=x$; the cases $w=y$ and $w=z$ follow by cyclic relabelling of the alternatives. Consider the pair $(P_1,P_2)$, where $P_1=\{(y,z)\}$ and $P_2$ is the strict preference relation induced by a linear order on $A$ that ranks $z$ above $x$ above $y$. Let $C$ be the choice function sequentially rationalized by $(P_1,P_2)$. Then
\[
C(\{x,y\})=x,\qquad
C(\{y,z\})=y,\qquad
C(\{x,z\})=z.
\]
Moreover, from $\{x,y,z\}$ the first rationale eliminates $z$, leaving $\{x,y\}$, from which the second rationale selects $x$. Hence $C(\{x,y,z\})=x$. \end{proof}

   \noindent We now complete the proof of the proposition. Fix distinct $x,y\in A$ and suppose that \(f_{\{x,y\}}(x,y)=x.\) The case $f_{\{x,y\}}(x,y)=y$ is symmetric. We show that agent 1 is always the dictator over the binary menus. In view of IAM and unanimity, it is enough to show that, for all distinct $p,q\in A$, \( f_{\{p,q\}}(p,q)=p.\)  We prove this through a sequence of claims.  Recall that since $f:\mathcal{S}^2\to\mathcal{S}$, the aggregate choice function $f(C_1,C_2)$ satisfies the expansion property $(\gamma)$ for every $(C_1,C_2)\in\mathcal{S}^2$.

\begin{claim}\label{cl_1}
For all $a\in A\setminus\{x,y\}$,
\[
f_{\{x,a\}}(a,x)=a.
\]
\end{claim}

\noindent\textit{Proof of Claim \ref{cl_1}.}
Fix $a\in A\setminus\{x,y\}$ and consider two choice functions $\bar C_1,\bar C_2\in\mathcal S$ with the following choices for the menus \(\{x,y\},\{y,a\},\{x,a\},\) and \(\{x,y,a\}\):
\begin{center}
\begin{tabular}{c|c|c|}
$\cdot$ & $\bar C_1$ & $\bar C_2$\\
\hline
$\{x,y\}$ & $x$ & $y$\\
$\{y,a\}$ & $a$ & $a$\\
$\{x,a\}$ & $a$ & $x$\\
$\{x,y,a\}$ & $a$ & $a$
\end{tabular}
\end{center}
The choice function $\bar C_1$ can be taken to be rational, for instance, one induced by a linear order ranking $a$ above $x$ above $y$. The existence of $\bar C_2$ follows from Lemma~\ref{lem_1}, applied to the alternatives $(y,x,a)$ with the choice $w=a$ from the three-element menu.

By the assumption $f_{\{x,y\}}(x,y)=x$ and menu-wise unanimity, we therefore have
\begin{center}
\begin{tabular}{c|c|c|c}
$\cdot$ & $\bar C_1$ & $\bar C_2$ & $f(\bar C_1,\bar C_2)$\\
\hline
$\{x,y\}$ & $x$ & $y$ & $x$\\
$\{y,a\}$ & $a$ & $a$ & $a$\\
$\{x,a\}$ & $a$ & $x$ & \\
$\{x,y,a\}$ & $a$ & $a$ & $a$
\end{tabular}
\end{center}

Suppose, toward a contradiction, that
\(
f_{\{x,a\}}(a,x)=x.
\)
Then, at the profile $(\bar C_1,\bar C_2)$, the aggregate choice is $x$ from both $\{x,a\}$ and $\{x,y\}$. Since $f(\bar C_1,\bar C_2)$ satisfies $(\gamma)$, it follows that
\(
f_{\{x,y,a\}}(\bar C_1,\bar C_2)=x.
\)
On the other hand,
\(
\bar C_1(\{x,y,a\})=\bar C_2(\{x,y,a\})=a,
\)
so menu-wise unanimity requires
\(
f_{\{x,y,a\}}(\bar C_1,\bar C_2)=a,
\)
a contradiction. Hence
\(
f_{\{x,a\}}(a,x)=a.
\)
\hfill$\square$

\begin{claim}\label{cl_2}
For all distinct $a,b\in A\setminus\{x,y\}$,
\[
f_{\{a,b\}}(a,b)=a.
\]
\end{claim}

\noindent\textit{Proof of Claim \ref{cl_2}.}
Fix distinct $a,b\in A\setminus\{x,y\}$. By Claim~\ref{cl_1},
\(
f_{\{b,x\}}(b,x)=b.
\)
Now apply Claim~\ref{cl_1} again, with $b$ and $x$ playing the roles of $x$ and $y$, respectively, and with $a$ as the third alternative. We obtain
\(
f_{\{b,a\}}(a,b)=a,
\)
or equivalently,
\(
f_{\{a,b\}}(a,b)=a.
\)
\hfill$\square$

\begin{claim}\label{cl_3}
For all $a\in A\setminus\{x,y\}$,
\[
f_{\{y,a\}}(y,a)=y, \quad
f_{\{x,a\}}(x,a)=x, \quad
f_{\{y,a\}}(a,y)=a, \quad
\text{and}\quad
f_{\{x,y\}}(y,x)=y.
\]
\end{claim}
\noindent The proof of Claim \ref{cl_3} can be found in Appendix \ref{appen_A_1}. Claims~\ref{cl_1}--\ref{cl_3}, together with menu-wise unanimity, show that if
\(
f_{\{x,y\}}(x,y)=x,
\)
then, for every binary menu $B\in \mathcal{A}$ and every profile $(C_1,C_2)\in\mathcal S^2$,
\[
f_B(C_1,C_2)=C_1(B).
\]
Thus, agent $1$ is the dictator over all binary menus. If instead $f_{\{x,y\}}(x,y)=y$, the symmetric argument shows that agent $2$ is the dictator over all binary menus. By Lemma~\ref{lem_3}, in either case, $f$ is dictatorial. This completes the proof of the proposition.  \end{proof}

We are now ready to complete the proof of theorem. As mentioned earlier, we use an induction on the number of agents where Proposition \ref{prop_1} serves as the base case. Next, we state the Induction Hypothesis. 

\noindent
\textbf{Induction hypothesis.} Suppose the theorem holds for $n-1$ agents. That is, for every choice aggregator \( h:\mathcal{S}^{n-1}\to\mathcal{S} \) satisfying IAM and unanimity, there exists an agent $i\in\{1,\ldots,n-1\}$ such that, for every profile in $\mathcal{S}^{n-1}$ and every menu $T\in\mathcal{A}$, the aggregate choice from $T$ coincides with the choice of agent $i$.

We show that the theorem holds for $n$ agents. Let $f:\mathcal{S}^n\to\mathcal{S}$ satisfy IAM and unanimity. Define a $n-1$-agent choice aggregator where the agent set is $\{1,3,\ldots,n\}$, $g:\mathcal{S}^{n-1}\to\mathcal{S} $ by
\[
g(C_1,C_3,\ldots,C_n)
=
f(C_1,C_1,C_3,\ldots,C_n).
\]
Since $f$ satisfies IAM and unanimity, so does $g$. Hence, by the induction hypothesis, $g$ is dictatorial. We distinguish two cases based on the dictator of $g$.
\medskip

\noindent
\textbf{Case 1:} Suppose that, for some $i\in\{3,\ldots,n\}$, agent $i$ is the dictator for $g$.

Without loss of generality, suppose that agent $n$ is the dictator for $g$. By IAM, for every menu $T\in\mathcal A$ and every profile $\boldsymbol C_N\in\mathcal S^n$ such that $C_1(T)=C_2(T)$, we have
\begin{equation}\label{eq_5}
f_T(\boldsymbol C_N)
=f_T(C_1,C_1,C_3,\ldots,C_n)
=C_n(T).
\end{equation}

Fix distinct $a,b\in A$ and consider an arbitrary profile $\boldsymbol C_N$ such that $C_n(\{a,b\})=a$. If $C_1(\{a,b\})=C_2(\{a,b\})$, the conclusion follows from \eqref{eq_5}. Thus, suppose, without loss of generality, that $C_1(\{a,b\})=a$ and $C_2(\{a,b\})=b$, since the roles of agents $1$ and $2$ in the following argument are interchangeable. Choose $c\in A\setminus\{a,b\}$ and construct $\bar C_1,\bar C_2,\bar C_n\in\mathcal S$ satisfying
\[
\begin{array}{c|ccc}
 & \bar C_1 & \bar C_2 & \bar C_n\\
\hline
\{a,b\}   & a & b & a\\
\{a,c\}   & c & c & a\\
\{b,c\}   & b & b & b\\
\{a,b,c\} & b & b & a
\end{array}
\]
where $\bar C_2$ and $\bar C_n$ may be taken to be rational, while the existence of $\bar C_1$ follows from Lemma~\ref{lem_1}. Let
\[
\bar{\boldsymbol C}_N
=(\bar C_1,\bar C_2,C_3,\ldots,C_{n-1},\bar C_n).
\]
By \eqref{eq_5},
\[
f_{\{b,c\}}(\bar{\boldsymbol C}_N)=b
\quad\text{and}\quad
f_{\{a,b,c\}}(\bar{\boldsymbol C}_N)=a.
\]
If $f_{\{a,b\}}(\bar{\boldsymbol C}_N)=b$, then expansion $(\gamma)$ would imply $f_{\{a,b,c\}}(\bar{\boldsymbol C}_N)=b$, a contradiction. Hence, $f_{\{a,b\}}(\bar{\boldsymbol C}_N)=a$. By IAM, it follows that $f_{\{a,b\}}(\boldsymbol C_N)=a$. By symmetry, an analogous conclusion holds when $C_n(\{a,b\})=b$.

Since $\{a,b\}$ and $\boldsymbol C_N$ were arbitrary, agent $n$ dictates $f$ on every binary menu. By Lemma~\ref{lem_3}, agent $n$ is a dictator for $f$.
\medskip

\noindent
\textbf{Case 2:} Suppose that agent $1$ is the dictator for the aggregator $g$.

Fix an arbitrary profile $D=(D_3,\ldots,D_n)\in \mathcal S^{n-2}$ of the remaining agents, and define a two-agent aggregator $h_D:\mathcal S^2\to\mathcal S$ by
\[
h_D(C_1,C_2):=f(C_1,C_2,D_3,\ldots,D_n).
\]
Since $f$ satisfies IAM, so does $h_D$. Moreover, \( h_D(C,C)=f(C,C,D_3,\ldots,D_n)=C \) by the dictatorship of agent $1$ in $g$. Thus, $h_D$ also satisfies unanimity. By Proposition~\ref{prop_1}, for every $D\in\mathcal S^{n-2}$, $h_D$ is dictated by either agent $1$ or agent $2$.

We now show that the identity of the dictator is independent of $D$. Suppose, toward a contradiction, that there exist two profiles $D=(D_3,\ldots,D_n)$ and $D'=(D'_3,\ldots,D'_n)$ such that agent $1$ dictates $h_D$, while agent $2$ dictates $h_{D'}$.

Fix three distinct alternatives $u,v,w\in A$ and consider two choice functions $C_1,C_2\in\mathcal S$ satisfying
\[
\begin{array}{c|cc}
 & C_1 & C_2\\
\hline
\{u,v\}   & u & v\\
\{u,w\}   & w & u\\
\{v,w\}   & v & v\\
\{u,v,w\} & v & v
\end{array}
\]
where the existence of $C_1$ follows from Lemma~\ref{lem_1}, while $C_2$ may be taken to be rational. For each $j=3,\ldots,n$, construct a rational choice function $\widehat C_j$ satisfying
\[
\widehat C_j(\{u,v\})=D_j(\{u,v\})
\quad\text{and}\quad
\widehat C_j(\{u,w\})=D'_j(\{u,w\}).
\]
Such a rational choice function exists since these two binary choices can be extended to a linear order. By IAM and the dictatorship of agent $1$ in $h_D$,
\[
\begin{aligned}
f_{\{u,v\}}(C_1,C_2,\widehat C_3,\ldots,\widehat C_n)
&=f_{\{u,v\}}(C_1,C_2,D_3,\ldots,D_n)\\
&=u.
\end{aligned}
\]
Similarly, by IAM and the dictatorship of agent $2$ in $h_{D'}$,
\[
\begin{aligned}
f_{\{u,w\}}(C_1,C_2,\widehat C_3,\ldots,\widehat C_n)
&=f_{\{u,w\}}(C_1,C_2,D'_3,\ldots,D'_n)\\
&=u.
\end{aligned}
\]
Hence, by expansion $(\gamma)$ for $f(C_1,C_2,\widehat C_3,\ldots,\widehat C_n)$, we have $f_{\{u,v,w\}}(C_1,C_2,\widehat C_3,\ldots,\widehat C_n) =u$. However, since $C_1(\{u,v,w\})=C_2(\{u,v,w\})=v$, IAM and the dictatorship of agent $1$ in $g$ imply
\[
\begin{aligned}
f_{\{u,v,w\}}(C_1,C_2,\widehat C_3,\ldots,\widehat C_n)
&=f_{\{u,v,w\}}(C_1,C_1,\widehat C_3,\ldots,\widehat C_n)\\
&=v,
\end{aligned}
\]
a contradiction. Therefore, every $h_D$ has the same dictator for all $D\in\mathcal S^{n-2}$, which implies that $f$ is dictatorial. 

As Case 1 and Case 2 are exhaustive, the proof of Theorem \ref{thm_1} is complete. \end{proof}

\section{Result on choice correspondences}\label{sec_4}
A \emph{choice correspondence} on \(\mathcal A\) is a map \(C:\mathcal A\to\mathcal A\) such that \(C(T)\subseteq T\) for every \(T\in\mathcal A\). Let $\mathcal{C}^*(\mathcal{A})$ denote the set of all choice correspondences on $\mathcal{A}$, while $\mathcal{D}^*(\mathcal{A}) \subseteq  \mathcal{C}^*(\mathcal{A})$ is called a domain (of admissible choice correspondences). Throughout this section, we identify a choice function as a singleton-valued choice correspondence.

\begin{definition}
A choice correspondence $C$ is two-stage sequentially rationalizable if there exists an ordered pair $(P_1,P_2)$ of two asymmetric binary relations on $A$ such that, for every $T\in\mathcal{A}$,
\[
C(T)=\max_{P_2}\big(\max_{P_1}(T)\big).
\]
\end{definition}

Note that unlike in the case of choice functions, the two rationales are not required to be jointly decisive. Their successive application is only required to yield a nonempty subset of every nonempty menu. Let \(\mathcal S^*\) be the domain of all two-stage sequentially rationalizable choice correspondences.

Similar to a choice function aggregator, a \textit{choice correspondence aggregator} is a map \(f:(\mathcal D^*)^n\to\mathcal D^*\).  The notion of unanimity for a choice correspondence aggregator is the same as that of a choice function aggregator. It says \(f(C,\ldots,C)=C\) for all \(C\in\mathcal D^*\). The same holds for a dictatorial choice correspondence aggregator. We now define monotone independence (MI), which is stronger than IAM, defined for choice function aggregators. Henceforth, in this section, we write an aggregator to denote a choice correspondence aggregator, unless specified otherwise.

For a profile \(\boldsymbol{C_N}=(C_1,\ldots,C_n)\), a menu \(T\), and \(x\in T\), write
\[
 S_{x,T}(\boldsymbol{C_N}):=\{i\in N:x\in C_i(T)\}.
\]
\begin{definition}
An aggregator \(f:(\mathcal D^*)^n\to\mathcal D^*\) satisfies \emph{monotone independence} (MI) if, for any two profiles \(\boldsymbol{C_N},\boldsymbol{C'_N}\), any menu \(T\), and any \(x\in T\),
\[
 S_{x,T}(\boldsymbol{C_N})\subseteq S_{x,T}(\boldsymbol{C'_N})
 \quad\Longrightarrow\quad
 \bigl[x\in f_T(\boldsymbol{C_N})
       \Longrightarrow x\in f_T(\boldsymbol{C'_N})\bigr].
\]
\end{definition}

\begin{remark}
In the classical framework of preference aggregation, Arrow's IIA requires that the collective choice from a menu depend solely on the individual preference orderings restricted to that menu. A choice-theoretic counterpart of this condition would allow the collective choice from a menu to depend on individual choices from all its submenus, including the menu itself. IAM strengthens this condition by requiring dependence solely on individual choices from the given menu. MI imposes further restrictions by treating the selection of each alternative from a menu as a separate issue, in the spirit of \citet{nehring-puppe-2010}. Under MI, the collective decision on each such issue depends solely on its supporting coalition and is monotone with respect to the inclusion of supporting coalitions. Thus, MI and IAM can be viewed as successive strengthenings of the choice-theoretic counterpart of Arrow's original independence condition.
\end{remark}
Our first result here again shows that on \(\mathcal S^*\), every aggregator satisfying unanimity and MI is dictatorial. 
\begin{theorem}\label{thm_2}
Let $f: (\mathcal{S}^*)^n \to \mathcal{S}^*$ be a choice aggregator satisfying unanimity and MI. Then $f$ is dictatorial.
\end{theorem}

We do not prove Theorem \ref{thm_2} directly. Instead, we prove another general result below and derive Theorem \ref{thm_2} as a corollary of that result. 

Let \(\mathcal D^*\) be a domain of choice correspondences containing every rational (single-valued) choice function induced by a linear order on \(A\). We assume that every \(C\in\mathcal D^*\) satisfies the following two properties:
\begin{itemize}
\item \emph{Expansion} (\(\gamma\)): for any two menus \(S,T\in \mathcal{A}\), \[
C(S)\cap C(T)\subseteq C(S\cup T).
\]
\item \emph{WWARP for correspondences}: for distinct \(x,y\in A\) and \(\{x,y\}\subseteq S\subseteq T\),
\[
 \bigl[C(\{x,y\})=\{x\}\ \text{and}\ x\in C(T)\bigr]
 \quad\Longrightarrow\quad y\notin C(S).
\]
\end{itemize}
Note that the WWARP for correspondences is different from WWARP for choice functions. In particular, \(x\in C(\{x,y\})\) alone does not mean \(C(\{x,y\})=\{x\}\).

Our next result is more general than the impossibility theorem restricted to sequentially rationalizable choice correspondences (Theorem \ref{thm_2}).

\begin{theorem}\label{thm_3}
Let \(\mathcal D^*\) contain all rational choice functions. Suppose every correspondence in \(\mathcal D^*\) satisfies expansion and WWARP for correspondences. Then, for every \(n\ge2\), every aggregator \( f:(\mathcal D^*)^n\longrightarrow\mathcal D^* \) satisfying MI and unanimity is dictatorial.
\end{theorem}

To prove Theorem~\ref{thm_3}, we first establish two lemmas and a proposition.

\begin{lemma}\label{CC_lem_1}
Let \(f:(\mathcal D^*)^n\to\mathcal D^*\) satisfy MI. For every menu \(T\), alternative \(x\in T\), and profiles \(\boldsymbol{C_N},\boldsymbol{C'_N}\),
\[
 S_{x,T}(\boldsymbol{C_N})=S_{x,T}(\boldsymbol{C'_N})
 \quad\Longrightarrow\quad
 \bigl[x\in f_T(\boldsymbol{C_N})
       \iff x\in f_T(\boldsymbol{C'_N})\bigr].
\]
Moreover, if \(f\) also satisfies unanimity and \(|T|\ge2\), then
\begin{equation}\label{CC_eq_1}
 S_{x,T}(\boldsymbol{C_N})=\emptyset
 \quad\Longrightarrow\quad x\notin f_T(\boldsymbol C_N).
\end{equation}
\end{lemma}
\begin{proof}
The first conclusion follows by applying the definition of MI in both directions. For the second, choose a rational choice function \(Q\) induced by a linear order that does not rank \(x\) first in \(T\). Then \(x\notin Q(T)\), so the unanimous profile \((Q,\ldots,Q)\) has the same (empty) support for \(x\) at \(T\) as \(\boldsymbol{C_N}\), i.e., \(S_{x,T}(Q,\ldots,Q)=S_{x,T}(\boldsymbol{C_N})=\emptyset\). Unanimity gives \(f_T(Q,\ldots,Q)=Q(T)\), which excludes \(x\). Therefore by the first conclusion \(x\notin f_T(\boldsymbol{C_N})\).
\end{proof}
The next lemma shows that under MI, dictatorship over binary menus extends over all menus.

\begin{lemma}\label{CC_lem_2}
Suppose \(f:(\mathcal D^*)^n\to\mathcal D^*\) satisfies MI and that
some agent \(d\in N\) dictates \(f\) on every binary menu, i.e.,
\[
 f_B(\boldsymbol{C_N})=C_d(B)
 \quad\text{for every }\boldsymbol{C_N}\in(\mathcal D^*)^n
 \text{ and every }B\in\mathcal A_2.
\]
Then agent \(d\) dictates \(f\) on every menu.
\end{lemma}
\begin{proof}
Fix an arbitrary profile \(\boldsymbol{C_N}\), a menu \(T\), and \(x\in T\). For a singleton menu, the conclusion is immediate. Assume \(|T|\ge2\).  Suppose first that \(x\in C_d(T)\). For each agent \(i\), choose a rational choice function \(\widehat C_i\) induced by a linear order which ranks \(x\) first in \(T\) if \(x\in C_i(T)\), and ranks some alternative in \(T\setminus\{x\}\) first otherwise. In particular, \(\widehat C_d\) ranks \(x\) first in \(T\). Thus, for all \(i\in N\) 
\begin{equation}\label{CC_eq_2}
x\in\widehat C_i(T)\iff x\in C_i(T).
\end{equation}
For every \(z\in T\setminus\{x\}\), as agent $d$ is the dictator over the binary menus, we have \(f_{\{x,z\}}(\boldsymbol{\widehat{C}_N})=\{x\}\). Expansion therefore yields \(x\in f_T(\boldsymbol{\widehat{C}_N})\). By (\ref{CC_eq_2}) and Lemma~\ref{CC_lem_1}, \(x\in f_T(\boldsymbol{C_N})\).

Now suppose \(x\notin C_d(T)\). Choose \(y\in T\setminus\{x\}\). For each \(i\), choose a rational choice function \(\widehat C_i\) that ranks \(x\) first in \(T\) if \(x\in C_i(T)\), and ranks \(y\) first in \(T\) otherwise. Again, the support for \(x\) at \(T\) is unchanged. Since \(\widehat C_d\) ranks \(y\) first, binary dictatorship implies for all \(z\in T\setminus\{y\}\)
\[
 f_{\{y,z\}}(\boldsymbol{\widehat{C}_N})=\{y\}.
\]
By expansion, \(y\in f_T(\boldsymbol{\widehat{C_N}})\). Furthermore, as \(f_{\{x,y\}}(\boldsymbol{\widehat{C_N}})=\{y\}\), WWARP for correspondences, with \(S=T\), gives \(x\notin f_T(\boldsymbol{\widehat{C_N}})\). By MI and Lemma \ref{CC_lem_1}, \(x\notin f_T(\boldsymbol{C_N})\). Thus \(x\in f_T(\boldsymbol{C_N})\) if and only if \(x\in C_d(T)\). Since \(x,T\), and \(C_N\) were arbitrary, \(f(\boldsymbol{C_N})=C_d\).
\end{proof}

The next proposition shows that Theorem~\ref{thm_3} holds for $n=2$.
\begin{proposition}\label{CC_prop_1}
Let \(n=2\). Under the assumptions of Theorem~\ref{thm_3}, every aggregator \(f:(\mathcal D^*)^2\to\mathcal D^*\) satisfying MI and unanimity is dictatorial.
\end{proposition}
The proof of this proposition can be found in Appendix \ref{appen_B_1}. 

\begin{proof}[Proof of Theorem~\ref{thm_3}] We now complete the proof of the theorem using an induction on \(n\). The case \(n=2\) follows from Proposition~\ref{CC_prop_1}. Suppose the theorem holds for \(n-1\ge2\) agents, and let \(f:(\mathcal D^*)^n\to\mathcal D^*\) satisfy MI and unanimity. Define \(g:(\mathcal D^*)^{n-1}\to\mathcal D^*\) as follows
\[
 g(C_1,C_3,\ldots,C_n)
   :=f(C_1,C_1,C_3,\ldots,C_n).
\]
The aggregator \(g\) satisfies MI and unanimity, as \(f\) does so, so it is dictatorial by the induction hypothesis. We distinguish two cases.

\smallskip\noindent
\textbf{Case 1: An agent \(j\in\{3,\ldots,n\}\) dictates \(g\).} Fix a profile \(\boldsymbol{C_N}\), a non-singleton menu \(T\), and an alternative \(x\in T\). Choose rational choice functions \(Q^-\) and \(Q^+\) such that \(x\notin Q^-(T)\) and \(x\in Q^+(T)\). The support for \(x\) at \(T\) in the original profile lies between its supports at
\[
 (Q^-,Q^-,C_3,\ldots,C_n)
 \quad\text{and}\quad
 (Q^+,Q^+,C_3,\ldots,C_n).
\]
Since \(j\) dictates \(g\), the aggregate at both profiles above coincides with \(C_j\). If \(x\in C_j(T)\), as \(S_{x,T}(Q^-,Q^-,C_3,\ldots,C_n)\subseteq S_{x,T}(\boldsymbol{C_N})\), MI implies that \(x\in f_T(\boldsymbol{C_N})\). If \(x \notin C_j(T)\), as \(S_{x,T}(\boldsymbol{C_N})\subseteq S_{x,T}(Q^+,Q^+,C_3,\ldots,C_n)\), MI again yields that \(x\notin f_T(\boldsymbol{C_N})\). Thus
\[
 x\in f_T(\boldsymbol{C_N})\iff x\in C_j(T).
\]
Since \(C_N\), \(T\), and \(x\) are arbitrary, agent \(j\) dictates \(f\).

\smallskip\noindent
\textbf{Case 2: The duplicated agent 1 dictates \(g\).} Fix an arbitrary profile \( D=(D_3,\ldots,D_n)\in (\mathcal D^*)^{n-2}\) of the remaining agents, and define
\[
 h_{D}(C_1,C_2)
  :=f(C_1,C_2,D_3,\ldots,D_n).
\]
This two-agent aggregator satisfies MI, as \(f\) does so. It also satisfies unanimity, since
\[
 h_{D}(C,C)
   =f(C,C,D_3,\ldots,D_n)=C
\]
by the dictatorship of agent 1 in \(g\). By Proposition~\ref{CC_prop_1}, for all \(D\in (\mathcal D^*)^{n-2}\), \(h_{D}\) is dictated by either agent 1 or agent 2. We show that the dictator is independent of \(D\). Fix any menu \(T\) with \(|T|\ge2\), any \(x\in T\), and a rational choice function \(Q\) with \(x\in Q(T)\). Let \( Q^+=(Q,\ldots,Q)\), and without loss of generality, suppose \(h_{Q^+}\) is dictated by agent 1. If agent 2 is the dictator for \(h_{D}\) where \(D=(D_3,\ldots,D_n)\; (\neq Q^+)\in (\mathcal D^*)^{n-2}\), choose rational choice functions \(C_1,C_2\) with
\[
 x\notin C_1(T) \text{ and } x\in C_2(T).
\]
Then \(h_{D}(C_1,C_2)\) selects \(x\) from \(T\), while \(h_{Q^+}(C_1,C_2)\) does not. Thus, \(x\in f_T(C_1,C_2,D_3,\ldots,D_n)\) but \(x\notin f_T(C_1,C_2,Q,\ldots,Q)\). However, as \(S_{x,T}(C_1,C_2,D_3,\ldots,D_n)\subseteq S_{x,T}(C_1,C_2,Q,\ldots,Q)\), this contradicts MI of \(f\). Therefore every \(h_{D}\) has the same dictator for all \(D\in (\mathcal D^*)^{n-2}\), which means that \(f\) is dictatorial.

This completes the induction and proves the theorem.
\end{proof}

\noindent To establish Theorem~\ref{thm_2} as a consequence of Theorem~\ref{thm_3}, we first establish the following lemma.

\begin{lemma}\label{CC_lem_3}
Every two-stage sequentially rationalizable choice correspondence satisfies expansion and WWARP for correspondences.
\end{lemma}

\begin{proof}
Let $(P_1,P_2)$ sequentially rationalize $C$, and write $M_1(T)=\max_{P_1}(T)$. First, we show that $C$ satisfies expansion. Suppose that $x\in C(S)\cap C(T)$. Since no element of either $S$ or $T$ dominates $x$ under $P_1$, we have $x\in M_1(S\cup T)$. Moreover,
\[
M_1(S\cup T)\subseteq M_1(S)\cup M_1(T).
\]
Since $x\in C(S)\cap C(T)$, no element of $M_1(S)\cup M_1(T)$ dominates $x$ under $P_2$. Consequently, no element of $M_1(S\cup T)$ dominates $x$ under $P_2$, and hence $x\in C(S\cup T)$.

Next, we show that $C$ satisfies WWARP. Suppose that $C(\{x,y\})=\{x\}$, $x\in C(T)$, and $\{x,y\}\subseteq S\subseteq T$. Since $x\in M_1(T)$, we have $x\in M_1(S)$. Suppose, toward a contradiction, that $y\in C(S)$. Then both $x$ and $y$ belong to $M_1(S)$ and, consequently, to $M_1(\{x,y\})$. Since $C(\{x,y\})=\{x\}$, it follows that $xP_2y$. But this contradicts $y\in C(S)$, since $x\in M_1(S)$. Therefore, $y\notin C(S)$.
\end{proof}

\begin{proof}[Proof of Theorem~\ref{thm_2}]
Note that $\mathcal S^*$ contains every rational choice function, since such a function can be sequentially rationalized by taking the first rationale to be empty and the second to be the strict preference relation induced by a linear order. Furthermore, by Lemma~\ref{CC_lem_3}, every choice correspondence in $\mathcal S^*$ satisfies expansion and WWARP for correspondences. The result now follows from Theorem~\ref{thm_3}.
\end{proof}

\section{Connections with Existing Arrovian Aggregation Results}\label{sec_5}
\subsection{Connections with \texorpdfstring{\citet{kretz2026arrovian}}{Kretz and Puppe (2026)}}\label{sec_5_1}
\citet{kretz2026arrovian} investigate the role of internal consistency properties of choice correspondences in determining the possibility of Arrovian aggregation. In particular, they highlight the importance of expansion in establishing dictatorship and discuss the possibility of aggregation under IAM. Our results relate to both aspects of their analysis.

\subsubsection{Recovering existing dictatorship results}
 Theorem 1 of \citet{kretz2026arrovian} establishes that every aggregator satisfying MI and unanimity on the domain of choice correspondences satisfying contraction (\(\alpha\)) and expansion (\(\gamma\)), is dictatorial. Formally, a choice correspondence \(C\) satisfies contraction (\(\alpha\)) if for all \(S,T\in \mathcal{A}\), \(C(S\cup T)\cap S\subseteq C(S)\). They further establish dictatorship on the domains of choice correspondences rationalizable by quasi-transitive relations, weak orders and linear orders. We first observe that these results follow as consequences of Theorem \ref{thm_3}.

To see this, note that contraction implies WWARP. Suppose that \(C(\{x,y\})=\{x\}\). By contraction (\(\alpha\)), if \(y\in C(S)\) for some menu \(S\supseteq\{x,y\}\), then \(y\in C(\{x,y\})\), a contradiction. Thus, a choice correspondence satisfying contraction (\(\alpha\)) necessarily satisfies WWARP. We therefore obtain the following corollary.

\begin{corollary}
    Let \(\mathcal D\) be a domain of choice correspondences containing all rational choice functions such that every \(C\in\mathcal D\) satisfies contraction and expansion. Then every aggregator \(f:\mathcal D^n\to\mathcal D\) satisfying monotone independence and unanimity is dictatorial.
\end{corollary}

Since each of the domains considered in Theorem 1 of \citet{kretz2026arrovian} contains all rational choice functions and satisfies contraction (\(\alpha\)) and expansion (\(\gamma\)), their dictatorship results follow immediately from the above corollary. Moreover, even in the presence of expansion (\(\gamma\)), WWARP is strictly weaker than contraction, as illustrated by the domain of RSMs, whose elements satisfy both expansion and WWARP but need not satisfy contraction (\(\alpha\)). Our general impossibility theorem thus identifies a weaker set of internal consistency requirements that is sufficient for dictatorship on domains containing all rational choice functions.

\subsubsection{From almost-dictatorship to complete dictatorship} One of the most interesting observations made by \citet{kretz2026arrovian} is that the impossibility of Arrovian aggregation is largely driven by expansion. Their Theorem 2 establishes that, when there are at least four alternatives, every aggregator on the domain of all choice correspondences satisfying expansion is almost dictatorial under MI and unanimity. More precisely, there exists an individual \(j\in N\) such that, for every profile \(\boldsymbol C_N\),

\[
f_T(\boldsymbol C_N)=C_j(T)
\quad\text{for every }T\in\mathcal A\setminus\{A\},
\]

and

\[
f_A(\boldsymbol C_N)\supseteq C_j(A).
\]

Thus, while individual \(j\) is a dictator on every proper menu, the aggregator retains some flexibility in determining the collective choice from the universal menu.

A simple example illustrates why expansion alone does not suffice to establish complete dictatorship. Consider the following aggregator for two individuals on the domain of choice correspondences satisfying expansion:

\[
f_T(C_1,C_2)=
\begin{cases}
C_1(T), & \text{if }T\subsetneq A,\\
C_1(A)\cup C_2(A), & \text{if }T=A.
\end{cases}
\]

It is straightforward to see that this aggregator satisfies MI and unanimity. It also preserves expansion (\(\gamma\)). Indeed, whenever an alternative is collectively chosen from two proper menus, expansion (\(\gamma\)) of \(C_1\) ensures that it is chosen by \(C_1\) from their union and hence is collectively chosen from their union, even if the union is the universal menu. If either of the two menus is the universal menu, expansion (\(\gamma\)) is trivially satisfied.

However, the aggregator does not preserve WWARP. To see this, consider two rational choice functions \(C_1\) and \(C_2\), with \(x\) and \(y\), respectively, as their highest-ranked alternatives. Then

\[
f_{\{x,y\}}(C_1,C_2)=\{x\},
\]

whereas

\[
f_A(C_1,C_2)=\{x,y\},
\]
Since \(x\) and \(y\) are both collectively chosen from \(A\), despite \(x\) being uniquely chosen from \(\{x,y\}\), the collective choice correspondence violates WWARP.

This example illustrates how the additional requirement of WWARP restricts the flexibility available to an aggregator under expansion (\(\gamma\)) alone. Our Theorem \ref{thm_3} complements Theorem 2 of \citet{kretz2026arrovian} by establishing that expansion, together with WWARP, is sufficient for complete dictatorship on any domain containing all rational choice functions. Furthermore, while their almost-dictatorship result is established for at least four alternatives, our impossibility theorem applies even when there are only three alternatives.

\subsubsection{From MI to IAM} In their concluding discussion, \citet{kretz2026arrovian} consider the possibility that imposing independence across alternatives within a menu may be unnecessarily restrictive. They accordingly introduce IAM as a weaker notion of independence and illustrate its implications using approval voting.

Our impossibility result for choice functions pursues this direction. In particular, we establish that even under the weaker requirement of IAM, every unanimous aggregator on the domain of RSMs is necessarily dictatorial. Thus, in the single-valued setting, relaxing both classical rationality to accommodate two-stage sequential decision-making and MI to IAM does not suffice to escape dictatorship. Whether IAM and unanimity suffice to establish dictatorship on the domain of two-stage sequentially rationalizable choice correspondences remains an open question.

\subsection{Connections with \texorpdfstring{\citet{katz2020limits} and \citet{sandroni2021comment}}{Katz and Sandroni (2020) and Sandroni and Sandroni (2021)}}\label{sec_5_2}
\citet{katz2020limits} revisit the classical impossibility results of Arrow and Sen by considering the aggregation of single-valued choice functions satisfying WWARP. They establish the existence of a non-dictatorial delegation rule satisfying their formulation of independence of irrelevant alternatives (IIA) and preserving WWARP. \citet{sandroni2021comment} investigate the possibility of Arrovian aggregation under more general relaxations of WARP. They consider domains containing all \textit{almost rational choice functions}, namely those whose violations of WARP are confined to comparisons in which the larger menu is the universal menu. On any such domain, they establish the existence of a non-dictatorial and unanimous aggregator satisfying a slightly different formulation of IIA.\footnote{The domain of RSMs does not contain all almost rational choice functions. Indeed, consider a choice function whose choices from all proper menus are rationalized by a linear order but whose choice from the universal menu differs from the highest-ranked alternative according to that order. Such a choice function is almost rational but violates expansion. Consequently, the possibility theorem of \citet{sandroni2021comment} does not apply to the domain of RSMs.} They also extend their result to choice correspondences.

There are two important differences between their framework and ours. First, they do not impose expansion (\(\gamma\)) as a consistency requirement on individual and collective choice functions. Second, their formulation of IIA (\cite{katz2020limits}) permits the identity of the decision-maker on a given menu to depend on individual choices from all submenus of that menu. More formally, a delegation rule \(\phi:\mathcal A\times\mathcal C^n\to N\) satisfies their IIA if, for any two profiles \(\boldsymbol C_N\) and \(\boldsymbol C'_N\) and any menu \(T\in\mathcal A\),
\[
C_i(S)=C'_i(S)
\quad\forall i\in N,\ \forall S\in\mathcal A
\text{ such that }S\subseteq T
\]
implies
\[
\phi(T,\boldsymbol C_N)
=
\phi(T,\boldsymbol C'_N).
\]
Thus, at the level of collective choices, their formulation of independence allows the aggregator to use more information than IAM. We now examine the implications of these two differences.

\subsubsection{Moderated delegation and expansion}\label{sec_5_2_1} The possibility result of \citet{katz2020limits} is based on a particular delegation rule, which they call the \textit{moderated delegation rule}. For two agents, the rule assigns agent 1 as the main decision-maker and transfers decision-making power to agent 2 whenever the latter's choice prevents a violation of WARP that would otherwise arise from agent 1's choice. Formally, an alternative \(x\in T\) is said to be \(T\)-anomalous for agent 1 if there exists a proper submenu \(S\subsetneq T\) such that \(x\in S\) and \(C_1(S)\neq x\). The aggregator associated with their moderated delegation rule is given by
\[
f_T(C_1,C_2)=
\begin{cases}
C_2(T) & \text{if }C_1(T)\text{ is }T\text{-anomalous for agent 1}\\
&\text{and }C_2(T)\text{ is not},\\
C_1(T) & \text{otherwise}.
\end{cases}
\]
Interestingly, the non-dictatorial nature of this rule disappears once expansion (\(\gamma\)) is imposed on individual choice functions.

\begin{proposition}
    The moderated delegation rule of \citet{katz2020limits}, when restricted to the domain of choice functions satisfying expansion (\(\gamma\)), is dictatorial.
\end{proposition} 

\begin{proof}
 Consider any menu \(T\in\mathcal A\) containing at least three alternatives. Suppose that \(C_1(T)\) is \(T\)-anomalous for agent 1 but \(C_2(T)=x\) is not. Then, in particular,
\[
C_1(\{x,y\})=x
\quad\forall y\in T\setminus\{x\}.
\]
Repeated applications of expansion (\(\gamma\)) yield
\[
C_1(T)=x=C_2(T).
\]
Consequently, it is impossible for \(C_1(T)\) to be \(T\)-anomalous for agent 1 while \(C_2(T)\) is not. Thus, \(f_T(C_1,C_2)=C_1(T)\).

For singleton and binary menus, no alternative can be anomalous, and hence the collective choice again coincides with the choice of agent 1. Therefore, the aggregator is dictatorial.\footnote{A similar observation applies to the aggregator constructed by \citet{sandroni2021comment}. Their aggregator departs from the choices of agent 1 only when her choices from all proper menus are rationalizable by a linear order, but her choice from the universal menu is inconsistent with that order. Since expansion rules out this possibility, their aggregator is also dictatorial when restricted to the domain of choice functions satisfying expansion.} \end{proof}

\subsubsection{Aggregation under a weaker notion of independence} The above discussion in Section \ref{sec_5_2_1} raises the question of whether the difference between our impossibility result and the possibility result of \citet{katz2020limits} and \citet{sandroni2021comment} is due solely to the additional requirement of expansion (\(\gamma\)), or whether the strengthening of independence to IAM also plays a role.  Indeed, \citet{sandroni2021comment} explicitly identify the possibility of non-dictatorial aggregation under a stronger notion of independence, corresponding to IAM in our framework, as a direction for future research.

Although the delegation rules constructed in both papers become dictatorial when restricted to the domain of RSMs, this does not necessarily preclude the existence of other non-dictatorial delegation rules on this domain under their weaker formulations of independence. The following proposition establishes such a possibility when there are exactly three alternatives.

\begin{proposition}\label{prop_5_2}
    Suppose that there are exactly three alternatives. Then, for \(n\geq 2\), there exists a non-dictatorial and unanimous aggregator on the domain of RSMs that is induced by a delegation rule satisfying the IIA condition of \citet{katz2020limits}.
    \end{proposition}

\begin{proof}
    Let \(A=\{x,y,z\}\) and consider two agents. Define a delegation rule under which agent 1 is the decision-maker on every proper menu, while agent 2 becomes the decision-maker on the universal menu if and only if the binary choices of agent 1 form a cycle. The associated aggregator is given by
\[
f_T(C_1,C_2)=
\begin{cases}
C_2(A), & \text{if }T=A\text{ and the binary choices}\\
&\text{of agent 1 form a cycle},\\
C_1(T), & \text{otherwise}.
\end{cases}
\]
Unanimity follows immediately from the definition. Moreover, the underlying delegation rule satisfies the IIA condition of \citet{katz2020limits}. Indeed, the identity of the decision-maker is fixed on every proper menu, while on the universal menu it depends only on individual choices from its binary submenus.\footnote{It is worth noting that the aggregator constructed in Proposition~\ref{prop_5_2} also satisfies the IIA condition of \citet{sandroni2021comment}. Their condition differs from that of \citet{katz2020limits} in that independence is imposed on the collective choice rather than on the identity of the decision-maker. Consequently, any aggregator induced by a delegation rule satisfying the IIA condition of \citet{katz2020limits} also satisfies the IIA condition of \citet{sandroni2021comment}.}

We next show that the aggregator preserves sequential rationalizability. If the binary choices of agent 1 do not form a cycle, the collective choice function coincides with \(C_1\), and hence is an RSM. On the other hand, if the binary choices of individual 1 form a cycle, the collective choice function retains these cyclic binary choices. Recall that, when there are exactly three alternatives, a choice function exhibiting cyclic binary choices is sequentially rationalizable by two rationales regardless of which alternative is chosen from the universal menu (see Lemma \ref{lem_1}). Thus, the collective choice function is an RSM in this case as well.

It is straightforward to see that \(f\) is non-dictatorial. For \(n>2\), the same construction can be employed by allowing the delegation rule to depend only on the choice functions of agents 1 and 2.

We now show that although \(f\) satisfies the IIA condition of \citet{katz2020limits}, it violates IAM, since otherwise \(f\) would be dictatorial by Theorem \ref{thm_1}. Consider the following three choice functions: 
\[
\begin{array}{c|ccc}
 & C_1 & C'_1 & C_2\\
\hline
\{x,y\}   & x & x & y\\
\{x,z\}   & x & z & x\\
\{y,z\}   & y & y & y\\
\{x,y,z\} & x & x & y
\end{array}
\]
Observe that \(C_1\) and \(C_2\) are rational choice functions, while \(C'_1\) is an RSM exhibiting cyclic binary choices. By construction,
\[
f_A(C_1,C_2)=x\neq y=f_A(C'_1,C_2).
\]
Thus, although the two profiles agree on the individual choices from the universal menu, the collective choice from that menu differs, thereby violating IAM. \end{proof}

The above results demonstrate that both the requirement of expansion (\(\gamma\)) and the strength of the independence condition are consequential for the possibility of non-dictatorial aggregation. While expansion eliminates the non-dictatorial feature of the moderated delegation rule of \citet{katz2020limits} and \cite{sandroni2021comment}, non-dictatorial aggregation on the domain of RSMs is possible under their formulation of IIA. Our impossibility result for RSMs thus highlights the significance of the stronger requirement of IAM.

\section{Concluding Remarks}\label{sec_6}

In this paper, we investigate whether relaxing classical rationality to accommodate sequential decision-making allows us to escape the dictatorial nature of Arrovian aggregation. Our results show that even on the domain of RSMs, unanimity and IAM are sufficient to establish dictatorship. For choice correspondences, we establish a more general impossibility result under MI, identifying expansion and WWARP as sufficient consistency requirements for dictatorship on any domain containing all rational choice functions.

Our analysis also highlights the interplay between the internal consistency requirements imposed on choice and the strength of the independence condition. While expansion eliminates the non-dictatorial nature of the delegation rules constructed by \citet{katz2020limits} and \citet{sandroni2021comment} on the domain of RSMs, our possibility result for three alternatives demonstrates that non-dictatorial aggregation on this domain can be achieved under their weaker formulations of independence.

Several questions remain open. First, given that IAM suffices to establish dictatorship on the domain of RSMs, a natural next step is to investigate whether the same conclusion holds on the domain of two-stage sequentially rationalizable choice correspondences. In the other direction, it would be interesting to examine whether our possibility result under submenu-based independence extends beyond the case of three alternatives.

Second, our analysis of sequentially rationalizable choice is restricted to choice functions and correspondences that are sequentially rationalizable by two rationales. A further direction of research is to investigate aggregation on domains of choice functions and correspondences that are sequentially rationalizable by more than two rationales, and to examine whether dictatorship persists as greater flexibility is allowed in individual and collective decision-making.

Finally, it would be interesting to identify restrictions on the domains of sequentially rationalizable choice functions and correspondences that permit non-dictatorial aggregation while retaining the desirable properties of unanimity and independence. Such an investigation could provide a better understanding of which features of sequentially rationalizable choice are responsible for the impossibility results established in this paper.

	\bibliographystyle{ecta}
	\setcitestyle{numbers}
	\bibliography{mybib}	

\begin{appendix}

\section{Omitted Proofs in Section \ref{sec_3}}
\subsection{Proof of Claim \ref{cl_3}}\label{appen_A_1}
\noindent\textit{Proof of Claim \ref{cl_3}.}
Recall that $x,y\in A$ are distinct alternatives such that $f_{\{x,y\}}(x,y)=x$. Fix $a\in A\setminus\{x,y\}$. By Claim~\ref{cl_1}, we have
\(
f_{\{x,a\}}(a,x)=a.
\)
Now apply Claim~\ref{cl_1} again, with $a$ and $x$ playing the roles of $x$ and $y$, respectively, and with $y$ as the third alternative. We obtain
\begin{equation}\label{eq_1}
f_{\{y,a\}}(y,a)=y.
\end{equation}

Next, we show that
\(
f_{\{x,a\}}(x,a)=x.
\) For this, we first derive the value of $f_{\{x,y,a\}}(x,a)$. Consider two choice functions
$\hat{C}_1,\hat{C}_2\in\mathcal{S}$ and the aggregate choice function
$f(\hat{C}_1,\hat{C}_2)$ as follows:
\begin{center}
\begin{tabular}{c|c|c|c}
$\cdot$ & $\hat C_1$ & $\hat C_2$ & $f(\hat C_1,\hat C_2)$\\
\hline
$\{x,y\}$ & $x$ & $y$ & $x$\\
$\{y,a\}$ & $y$ & $a$ & $y$\\
$\{x,a\}$ & $x$ & $x$ & $x$\\
$\{x,y,a\}$ & $x$ & $a$ & 
\end{tabular}
\end{center}
To see the existence of $\hat C_1$ and $\hat C_2$, note that $\hat C_1$ may be taken to be rational, while $\hat C_2$ is obtained from Lemma~\ref{lem_1} by an appropriate relabelling. The choices of $f(\hat C_1,\hat C_2)$ at the menus $\{x,y\}$, $\{y,a\}$, and $\{x,a\}$ follow from our initial assumption, \eqref{eq_1}, and menu-wise unanimity, respectively. At the profile $(\hat C_1,\hat C_2)$, the aggregate choice is $x$ from both $\{x,a\}$ and $\{x,y\}$. Since $f(\hat C_1,\hat C_2)$ satisfies $(\gamma)$, it follows that
\(
f_{\{x,y,a\}}(\hat C_1,\hat C_2)=x.
\) Hence, by IAM,
\begin{equation}\label{eq_2}
f_{\{x,y,a\}}(x,a)=x.
\end{equation}
We now show that
\(
f_{\{x,a\}}(x,a)=x.
\) Consider $\tilde C_1,\tilde C_2\in\mathcal S$ where both are rational choice functions with the following choices:
\begin{center}
\begin{tabular}{c|c|c|c}
$\cdot$ & $\tilde C_1$ & $\tilde C_2$ & $f(\tilde C_1,\tilde C_2)$\\
\hline
$\{x,y\}$ & $x$ & $y$ & $x$\\
$\{y,a\}$ & $a$ & $a$ & $a$\\
$\{x,a\}$ & $x$ & $a$ & \\
$\{x,y,a\}$ & $x$ & $a$ & $x$
\end{tabular}
\end{center}
The choices of $f(\tilde C_1,\tilde C_2)$ at the menus $\{x,y\}$, $\{y,a\}$, and $\{x,y,a\}$ follow from our initial assumption, menu-wise unanimity, and \eqref{eq_2}, respectively.

Suppose, toward a contradiction, that
\(
f_{\{x,a\}}(x,a)=a.
\) Then, at the profile $(\tilde C_1,\tilde C_2)$, the aggregate choice is $a$ from both $\{y,a\}$ and $\{x,a\}$. Since $f(\tilde C_1,\tilde C_2)$ satisfies $(\gamma)$, it follows that
\(
f_{\{x,y,a\}}(\tilde C_1,\tilde C_2)=a.
\)
This contradicts \eqref{eq_2}, since
\(
\tilde C_1(\{x,y,a\})=x
\quad\text{and}\quad
\tilde C_2(\{x,y,a\})=a.
\)
Therefore,
\begin{equation}\label{eq_3}
 f_{\{x,a\}}(x,a)=x.   
\end{equation}

We are now left to show that $f_{\{y,a\}}(a,y)=a$ and $f_{\{x,y\}}(y,x)=y$. To establish the first equality, observe that the argument used to derive \eqref{eq_3} from the initial assumption $f_{\{x,y\}}(x,y)=x$ depends only on the fact that the aggregate selects the first agent's choice from one binary menu and on the availability of a third alternative. Since, by Claim~\ref{cl_1},
\(
f_{\{x,a\}}(a,x)=a,
\)
we may apply exactly the same argument with $a$ and $x$ playing the roles of $x$ and $y$, respectively, and with $y$ as the third alternative. It follows that
\begin{equation}\label{eq_4}
f_{\{y,a\}}(a,y)=a.
\end{equation}

Finally, by \eqref{eq_3},
\(
f_{\{x,a\}}(x,a)=x.
\)
Applying Claim~\ref{cl_1} with $a$ playing the role of $y$ and $y$ as the third alternative, we obtain
\[
f_{\{x,y\}}(y,x)=y.
\]
This completes the proof of the claim. \hfill$\square$

\section{Omitted Proofs in Section \ref{sec_4}}
\subsection{Proof of Proposition \ref{CC_prop_1}}\label{appen_B_1}
\begin{proof}
We first show that one agent dictates all binary menus when both individuals make singleton choices. By Lemma~\ref{CC_lem_1}, the aggregate on a binary menu \(B\) depends only on the individual choices from \(B\). In view of this, with a slight abuse of notation, for \(u,v\in B\), let \(f_B(u,v)\) denote this aggregate when \(C_1(B)=\{u\}\) and \(C_2(B)=\{v\}\). By unanimity, for all \(u\in B\)
\[
 f_B(u,u)=\{u\}.
\]

Fix distinct \(x,y\in A\). By nonemptiness and without loss of generality, we may assume that \(x\in f_{\{x,y\}}(x,y)\). We begin with a propagation claim.

\medskip\noindent
\begin{claim}\label{cl_5}
If \(x\in f_{\{x,y\}}(x,y)\), then for every \(a\notin\{x,y\}\),
\begin{equation*}
    f_{\{x,a\}}(a,x)=\{a\}.
\end{equation*}
\end{claim}
\noindent\emph{Proof of Claim \ref{cl_5}.} Take two rational choice functions \(C_1\) and \(C_2\) induced, on \(\{x,y,a\}\), by
\[
 a\succ_1 x\succ_1 y,
 \qquad y\succ_2 x\succ_2 a.
\]
Then \(C_1(\{x,y\})=\{x\}\) and \(C_2(\{x,y\})=\{y\}\); from \(\{x,a\}\), \(C_1(\{x,a\})=\{a\}\) and \(C_2(\{x,a\})=\{x\}\); and from \(\{x,y,a\}\), \(C_1(\{x,y,a\})=\{a\}\) and \(C_2(\{x,y,a\})=\{y\}\). If \(x\in f_{\{x,a\}}(a,x)\), \(x\in f_{\{x,y\}}(x,y)\) and expansion imply that \(x\) belongs to the aggregate choice from \(\{x,y,a\}\). This contradicts (\ref{CC_eq_1}), since \(S_{x,\{x,y,a\}}(C_1,C_2)=\emptyset\). Hence \(x\) is excluded from \(f_{\{x,a\}}(a,x)\). As \(f_{\{x,a\}}(a,x)\) is non-empty, it must be that \(f_{\{x,a\}}(a,x)=\{a\}\). \hfill\(\square\)

\medskip\noindent
\begin{claim}\label{cl_6}
 If \(x\in f_{\{x,y\}}(x,y)\), then for any distinct
\(a,b\in A\setminus\{x,y\}\),
\begin{equation*}
f_{\{a,b\}}(a,b)=\{a\}.
\end{equation*}   
\end{claim}
\noindent\emph{Proof of Claim \ref{cl_6}.} Claim \ref{cl_5} gives \(f_{\{x,b\}}(b,x)=\{b\}\). Apply Claim \ref{cl_5} again, with \(b,x,a\) in the roles of \(x,y,a\), respectively. We obtain \(f_{\{b,a\}}(a,b)=\{a\}\), as desired. \hfill\(\square\)

\medskip
Before the third claim, observe that whenever both agents choose distinct singletons from a binary menu, the aggregate must also be singleton-valued, i.e., for all distinct \(a,b\in A\), either \(\{a\}= f_{\{a,b\}}(r,s)\) or \(\{b\}= f_{\{a,b\}}(r,s)\) where \(r,s\in \{a,b\}\) are distinct. To see this, suppose that \(f_{\{u,v\}}(u,v)=\{u,v\}\) for some distinct \(u,v\in A\), and choose \(w\notin\{u,v\}\). Since \(u\) belongs to this aggregate, Claim \ref{cl_5} gives \(f_{\{u,w\}}(w,u)=\{w\}\). Since \(v\) also belongs to the aggregate, using arguments as in Claim \ref{cl_5} with the roles of agents 1 and 2 interchanged gives \(f_{\{v,w\}}(v,w)=\{w\}\). But applying Claim \ref{cl_5} to \(f_{\{u,w\}}(w,u)=\{w\}\), with \(w,u,v\) in the roles of \(x,y,a\), yields \(f_{\{v,w\}}(v,w)=\{v\}\), a contradiction. Consequently, for all distinct \(u\neq v\)
\begin{equation}\label{CC_eq_5}
   f_{\{u,v\}}(u,v)\in\bigl\{\{u\},\{v\}\bigr\}.  \end{equation}

\medskip\noindent
\begin{claim}\label{cl_7}
If \(x\in f_{\{x,y\}}(x,y)\), then for every
\(a\notin\{x,y\}\),
 \begin{align} \label{CC_eq_6}
 f_{\{y,a\}}(y,a)&=\{y\}, &
 f_{\{x,a\}}(x,a)&=\{x\}, \nonumber\\
 f_{\{y,a\}}(a,y)&=\{a\}, &
 f_{\{x,y\}}(y,x)&=\{y\}.
 \end{align}
 \end{claim}
 \noindent\emph{Proof of Claim \ref{cl_7}.}
Claim \ref{cl_5} gives \(f_{\{x,a\}}(a,x)=\{a\}\); applying Claim \ref{cl_5} again, with \(a,x,y\) as the three alternatives, gives \(f_{\{y,a\}}(y,a)=\{y\}\).

We establish a second propagation implication, valid for any three distinct alternatives \(u,v,w\):
\begin{equation}\label{CC_eq_7}
 f_{\{u,v\}}(u,v)=\{u\}
 \quad\Longrightarrow\quad
 f_{\{u,w\}}(u,w)=\{u\}.
\end{equation}
Consider first the rational choice functions \(C_1\) and \(C_2\) induced by
\[
 u\succ_1 v\succ_1 w,
 \qquad v\succ_2 u\succ_2 w.
\]
We have \(f_{\{u,v\}}(u,v)=\{u\}\) by hypothesis and \(f_{\{u,w\}}(u,u)=\{u\}\) by unanimity. Therefore, expansion implies that \(u\in f_{\{u,v,w\}}(u,v)\). At this larger menu \(\{u,v,w\}\), only agent 1 selects \(u\), i.e., \(S_{u,\{u,v,w\}}(C_1,C_2)=\{1\}\). Next, consider rational choice functions \(\hat{C}_1,\hat{C}_2\) induced by
\[
 u\succ_1 w\succ_1 v,
 \qquad w\succ_2 v\succ_2 u.
\]
At the larger menu \(\{u,v,w\}\), agent 1 again selects \(u\) and agent 2 does not, i.e., \(S_{u,\{u,v,w\}}(\hat{C}_1,\hat{C}_2)=\{1\}\). Therefore, by Lemma~\ref{CC_lem_1}, \(u\in f_{\{u,v,w\}}(u,w)\).

Suppose, contrary to (\ref{CC_eq_7}), that \(f_{\{u,w\}}(u,w)\ne\{u\}\). By (\ref{CC_eq_5}), \(f_{\{u,w\}}(u,w)=\{w\}\). At \((\hat{C}_1,\hat{C}_2)\), both agents choose \(w\) from \(\{v,w\}\), so the aggregate choice is also \(\{w\}\) by unanimity. Expansion gives \(w\in f_{\{u,v,w\}}(u,w)\). However, we also have \(f_{\{u,w\}}(u,w)=\{w\}\), so WWARP for correspondences implies \(u\notin f_{\{u,v,w\}}(u,w)\), a contradiction. This proves (\ref{CC_eq_7}).

We now show the other conclusions in (\ref{CC_eq_6}). By (\ref{CC_eq_5}), our initial assumption implies \(f_{\{x,y\}}(x,y)=\{x\}\). Hence (\ref{CC_eq_7}) gives \(f_{\{x,a\}}(x,a)=\{x\}\). Applying (\ref{CC_eq_7}) to \(f_{\{x,a\}}(a,x)=\{a\}\) (from Claim \ref{cl_5}), with \(a,x,y\) in the roles of \(u,v,w\), gives \(f_{\{y,a\}}(a,y)=\{a\}\). Finally, Claim \ref{cl_5} applied to \(f_{\{x,a\}}(x,a)=\{x\}\), with \(y\) as the third alternative, gives \(f_{\{x,y\}}(y,x)=\{y\}\). This completes Claim \ref{cl_7}. \hfill\(\square\)

\medskip
Claims \ref{cl_5}--\ref{cl_7}, together with unanimity, establish that if \(x\in f_{\{x,y\}}(x,y)\), then
\begin{equation}\label{CC_eq_8}
 f_{\{u,v\}}(u,v)=\{u\},\qquad
 f_{\{u,v\}}(v,u)=\{v\}
 \quad\text{for all distinct }u,v\in A.
\end{equation}
This shows that agent 1 is the dictator of \(f\) when both agents choose singletons from the binary menus. To complete the proof for Proposition \ref{CC_prop_1}, it remains to extend (\ref{CC_eq_8}) to set-valued individual choices from binary menus. Fix a binary menu \(B=\{u,v\}\), an alternative \(z\in B\), and an arbitrary profile \((C_1,C_2)\). Let \(S=\{i\in\{1,2\}\mid z\in C_i(B)\}\). Choose rational choice functions \(Q_1,Q_2\) such that
\[
 Q_i(B)=\{z\}\quad\text{if }i\in S,
 \qquad Q_i(B)=B\setminus\{z\}\quad\text{if }i\notin S.
\]
The choices \(Q_i(B)\) are singletons, and by (\ref{CC_eq_8}), we have
\begin{equation}\label{CC_eq_9}
 z\in f_B(Q_1,Q_2)
 \quad\Longleftrightarrow\quad 1\in S.
\end{equation}
Since \(S_{z,B}(Q_1,Q_2)=S_{z,B}(C_1,C_2)\) by Lemma~\ref{CC_lem_1} and (\ref{CC_eq_9})
\[
 z\in f_B(C_1,C_2)
 \quad\Longleftrightarrow\quad z\in f_B(Q_1,Q_2)\quad\Longleftrightarrow\quad 1\in S \quad\Longleftrightarrow\quad z\in C_1(B).
\]
 So, \(f_B(C_1,C_2)=C_1(B)\) even if one or both individual choices are set-valued. Thus agent 1 dictates every binary menu. Lemma~\ref{CC_lem_2} now establishes that agent 1 dictates every menu, completing the proof of the proposition.
\end{proof}

\end{appendix}	
	
\end{document}